\documentclass[11pt]{article}
\usepackage[utf8]{inputenc}
\usepackage{booktabs}
\usepackage{multirow}
\usepackage{tabularx}
\usepackage{amsmath}
\usepackage{amssymb}
\usepackage[numbers,sort&compress]{natbib}
\usepackage{comment}
\usepackage{float}
\usepackage{placeins}
\usepackage{needspace}
\usepackage{soul}

\usepackage{caption}
\usepackage{xcolor}
\usepackage[margin=2cm]{geometry}
\usepackage{graphicx}
\usepackage[pdfusetitle,hyperfootnotes=false,colorlinks=true,linkcolor=blue,citecolor=purple]{hyperref}
\usepackage{subcaption}
\usepackage{dsfont}
\usepackage{tikz}

\usepackage{fancyhdr}
\parskip=\medskipamount

\graphicspath{{images/}}
\makeatletter
\renewcommand{\maketitle}{%
  \thispagestyle{empty}
  \begin{center}
    \vspace*{5mm}
    {\LARGE\bfseries \@title\par}
    \vspace{0.5in}
    {\large \@author\par}
    {\small\itshape \authoraffiliation\par}
  \end{center}
  \vspace{0.6in}
}
\makeatother

\definecolor{dgreen}{rgb}{0,0.5,0}
\definecolor{dpink}{rgb}{1,0.3,0.3}
\definecolor{darkblue}{rgb}{0,0,0.6}
\definecolor{purple}{rgb}{0.4,.2,0.7}
\definecolor{avocadogreen}{RGB}{86,130,3}

\newcommand{\paperrepo}{\detokenize{github.com/Canonical111/iterative_public}}
\newcommand{\paperrepolink}[1]{\href{https://\paperrepo}{\textcolor{darkblue}{#1}}}

\title{Reconstructing 2D CFT Spectra\texorpdfstring{\\}{ }%
with the Iterative Modular Bootstrap}
\author{Zechuan Zheng}
\newcommand{\authoraffiliation}{%
  Perimeter Institute for Theoretical Physics\\
  31 Caroline Street North, Waterloo, Ontario N2L~2Y5, Canada}
\newcommand{\TOneRelevant}{eleven}

\newcommand{\TOneFloor}{0.05}

\newcommand{\TOneLocalCut}{14.071}
\newcommand{\TOneTwistedCut}{14.006}
\newcommand{\TOneTwistThreshold}{0.009793771847}
\newcommand{\TOneSpinTwentyTwist}{[0.01230,0.01285]}
\newcommand{\TOneLocalTwistFloor}{0.01037}
\newcommand{\TOneTwistCutoff}{29}

\newcommand{\ExampleLowCut}{0.08}
\newcommand{\ExampleHighCut}{0.10}
\newcommand{\ExampleCountUpper}{0.7}
\newcommand{\ExampleCountLower}{0.3}

\newcommand{\TOneSymmetry}{$\mathbb Z_2$ self-gauging}
\newcommand{\TTwoSymmetry}{None imposed}
\newcommand{\TThreeSymmetry}{$\mathrm{SO}(3)_7$ lines}
\newcommand{\TPairSymmetry}{$\mathbb Z_2$ gauging}

\newcommand{\TGaugedCharge}{1.17135451945(96)}
\newcommand{\CandidateBoundsRows}{%
  $\mathcal T_1$ & $1.1175252621683089767125983176249243(41)$ & \TOneSymmetry
    & $0.08947065101869387857268310191396(12)$ \\
  $\mathcal T_2$ & $1.148117(34)$ & \TTwoSymmetry & $0.065970(11)^{\dagger}$ \\
  $\mathcal T_3$ & $1.16207791732924(23)$ & \TThreeSymmetry
    & $0.078077436527534(42)$ \\
  $\mathcal T_4$ & $\TGaugedCharge$ & \multirow{2}{*}{\TPairSymmetry}
    & $0.0893253958(15)$ \\
  $\widehat{\mathcal T}_4$ & $\TGaugedCharge$ &
    & $0.05491246537(23)$ \\
}

\newcommand{\CandidateInputRows}{%
  $\mathcal T_1$ & $(1,1.120]^{*}$ & \TOneSymmetry
    & $\Delta_{\mathrm{gap}}\geq\TOneFloor$ \\
  & $[1.115,1.119]$ & & At most four below $0.80$ \\
  \addlinespace
  $\mathcal T_2$ & $[1.147,1.149]$ & \TTwoSymmetry
    & 13 fitted intervals below $2$ (isolation unresolved) \\
  \addlinespace
  $\mathcal T_3$ & $(1,1.163]$ & \TThreeSymmetry
    & At most one singlet below $2$ \\
  & $(1,1.163]$ & & At most 13 below $2$ across all sectors \\
  & $(1,1.200]$ & & At most five below $0.75$ \\
  & $[1.161,1.163]$ & & $\Delta_{\mathrm{gap}}\geq 0.05$ \\
  \addlinespace
  $\mathcal T_4,\widehat{\mathcal T}_4$ & $[1.170,1.172]$ & \TPairSymmetry
    & In each theory, two fitted intervals below $0.145$, one
      scalar in $[0.145,0.16)$ and at most one in $[0.16,0.28)$ \\
  \addlinespace[3pt]
  & $[1.170,1.172]$ & & In each theory, three rounded intervals
    below $0.16$ and at most one scalar in $[0.16,0.28)$ \\
}

\newcommand{\TOneSphereBounds}{33}
\newcommand{\TOneAdditionalBounds}{113}
\newcommand{\TOneAllowedTriples}{146}
\newcommand{\TOneNonzeroTriples}{77}

\newcommand{\TOneSignedOPERows}{%
  $C_{226}$ & $+0.500078302$ & $+0.500078559$ & $+0.500078466$ \\
  $C_{233}$ & $+0.936784327$ & $+0.936784860$ & $+0.936784784$ \\
  $C_{336}$ & $+0.629575614$ & $+0.629576472$ & $+0.629575729$ \\
  $C_{222}$ & $-0.301777109$ & $-0.301775264$ & $-0.301776546$ \\
}

\newcommand{\TOneGenusShare}{97.70\%}

\begin{document}
\renewcommand*{\thefootnote}{\fnsymbol{footnote}}
\maketitle

\begin{abstract}
\noindent
We develop an iterative modular bootstrap that exploits the integrality
of Virasoro primary multiplicities to progressively refine bounds on the
spectrum. Under simple assumptions on the low-lying spectrum and
symmetries, we find evidence that modular invariance and unitarity can
isolate the spectra of several recently proposed irrational conformal
field theories. In our most precise example, we determine both the
central charge and the lowest nontrivial scaling dimension to
at least 30 decimal places. This approach opens the possibility of
systematically mapping out the space of two-dimensional Virasoro
conformal field theories.
\end{abstract}
\clearpage

\setcounter{tocdepth}{3}

\tableofcontents
\clearpage
\renewcommand*{\thefootnote}{\arabic{footnote}}
\setcounter{footnote}{0}

\section{Introduction}
\label{sec:intro}

How much of the spectrum of a two-dimensional conformal field theory (CFT)
can we reconstruct from modular invariance? The modular bootstrap turns
this question into a series of optimization problems, such as finding the
largest gap above the vacuum allowed by modular invariance and unitarity
at fixed central charge $c$~\cite{Hellerman:2009bu,Friedan:2013cba}.

Consider a compact unitary CFT with a unique vacuum. Exchanging the two
cycles of the torus sends its modulus $\tau$ to $-1/\tau$ and leaves
the partition function invariant. Equating the two expansions in Virasoro
characters gives the modular crossing equation~\cite{Cardy:1986ie,Collier:2016cls}
\begin{equation}
 F_{0,0}+\sum_{(h,\bar h)\ne(0,0)} n_{h,\bar h}F_{h,\bar h}=0,\qquad
 F_{h,\bar h}(\tau)=
 \chi_h(\tau)\overline{\chi_{\bar h}(\tau)}
 -\chi_h(-1/\tau)\overline{\chi_{\bar h}(-1/\tau)} .
 \label{eq:crossing}
\end{equation}
Here $\chi_h(\tau)$ is the character of the irreducible Virasoro module
of weight $h$, and $n_{h,\bar h}$ counts primaries with left and right
weights $(h,\bar h)$. Each such primary has scaling dimension
$\Delta=h+\bar h$ and spin $J=h-\bar h$.

Equation~\eqref{eq:crossing} closely resembles the crossing equation for
the four-point function of a scalar primary $\phi$ of dimension
$\Delta_\phi$~\cite{Rattazzi:2008pe},
\begin{equation}
  \sum_{\mathcal{O}} \lambda_{\phi\phi\mathcal{O}}^2\,
  F^{\Delta_\phi}_{\Delta,\ell}(u,v) = 0 ,
  \label{eq:bootstrap}
\end{equation}
where $u$ and $v$ are the conformal cross ratios. The sum runs over
primaries $\mathcal O$ of dimension $\Delta$ and spin $\ell$ in the
operator product expansion (OPE) of $\phi$ with itself. Here
$\lambda_{\phi\phi\mathcal O}$ is the OPE coefficient and
$F^{\Delta_\phi}_{\Delta,\ell}$ is the difference between the conformal
block contributions of $\mathcal O$ in the two channels.
In both equations, a sum of known functions with nonnegative coefficients
must vanish. This is why the linear functional methods developed for
four-point crossing also apply to the modular bootstrap~\cite{Friedan:2013cba,Collier:2016cls}.

A single four-point function can tightly constrain the spectrum without
isolating an interacting CFT. The three-dimensional Ising model, for
example, appears to fall just short of saturating the scalar gap bound
from the four-point function of the spin field~\cite[Sec.~5.1]{Ghosh:2026dse}.
By analogy, one might expect that isolating a two-dimensional CFT requires
modular invariance at higher genus~\cite{Cho:2017fzo,Keller:2017iql}
or a joint analysis of torus and four-point
crossing~\cite{Friedan:2013cba,Collier:2017shs}.

This analogy overlooks the integrality of the multiplicities in
\eqref{eq:crossing}, a constraint that can sharply improve bounds from
the torus alone~\cite{Fitzpatrick:2023lvh,Chiang:2023qgo,Benjamin:2026qyi}.
In \eqref{eq:bootstrap}, one can try to offset a small shift in the
dimension of a light operator by continuously adjusting the squared
OPE coefficients of heavier operators. On the torus, each primary
contributes one copy of its character product. The multiplicities
$n_{h,\bar h}$ admit no such infinitesimal adjustment, so even a small
shift in the light spectrum may require a substantial rearrangement of
the heavy spectrum.

Here we show that modular invariance and positivity can severely restrict
such rearrangements. We first bound the number of primaries of a given
spin in an interval of scaling dimensions. Once these bounds fix
the number of primaries, we can constrain their individual dimensions.
We then use the tighter intervals to count and locate further primaries.

We apply this \emph{iterative modular bootstrap} to several candidate
irrational CFTs recently identified through boundary
crossing~\cite{Mazac:2026bbq}. For some of these candidates we reconstruct
much of the low-lying spectrum and tightly constrain the central charge.
For $\mathcal T_1$, the upper and lower bounds agree when rounded to
31 decimal places for $c$ and 30 for the scalar gap
(Table~\ref{tab:candidates}).
These results suggest that modular invariance, unitarity and integrality,
together with a few assumptions about the light spectrum and symmetries,
may determine the entire spectrum of certain CFTs.

\section{The iterative modular bootstrap}
\label{sec:method}

As in the conventional numerical bootstrap, we use linear functionals
to obtain certified bounds. The basic building block of our algorithm
is the integrality bootstrap~\cite{Fitzpatrick:2023lvh,Chiang:2023qgo,Benjamin:2026qyi}.
We alternate between locating new primaries and refining the bounds
on their dimensions.

For now, fix $c$ and suppress spin and symmetry labels. Write $F_0$
for the vacuum contribution to a crossing equation and $F(\Delta)$
for that of one nonvacuum primary. Once we have located $k$ such
primaries in intervals $I_i$, we can write \eqref{eq:crossing} as
\begin{equation}
 F_0+\sum_{i=1}^{k} F(\Delta_i)
    +\sum_{\Delta>0} n_\Delta F(\Delta)=0,
 \qquad \Delta_i\in I_i .
 \label{eq:overview}
\end{equation}
The intervals can be wide and may overlap. We list degenerate primaries
separately, each with unit weight. In the last sum, $n_\Delta$ counts
only the unlisted copies at dimension $\Delta$. This sum includes the
heavy tail and any unlisted light primaries. We list any primaries
specified by the input intervals from the outset. Otherwise $k=0$
initially.

\begin{enumerate}
 \item Resolve. For several trial dimensions $\Delta_{\mathrm{trial}}$,
 bound the count $N(\Delta<\Delta_{\mathrm{trial}})
 =\sum_{\Delta<\Delta_{\mathrm{trial}}} n_\Delta$.
 This count is linear in the unlisted multiplicities,
 which we allow to take any nonnegative real values when deriving the
 bounds. Suppose, for example, that starting with $k=0$ we obtain
 \[
  N(\Delta<\ExampleLowCut)\leq\ExampleCountUpper,\qquad
  N(\Delta<\ExampleHighCut)\geq\ExampleCountLower .
 \]
 Since the actual counts are nonnegative integers, the first must vanish
 and the second must be at least one. Thus the lightest nonvacuum
 primary satisfies $\ExampleLowCut\leq\Delta_1<\ExampleHighCut$.

 \item Refine. Transfer each newly located copy to the first
 sum in \eqref{eq:overview} with unit weight. Use crossing to bound each
 $\Delta_i$ while allowing the other listed dimensions to vary within
 their intervals.

 \item Branch. When several integer counts or symmetry assignments
 remain possible, we can treat each case separately. We retain every
 case until we prove a contradiction (Appendix~\ref{app:branches}).

 \item Repeat. Narrower intervals limit how much the contributions
 of the listed primaries can vary. Counting again can then reveal
 further primaries.
\end{enumerate}

To see how refinement works in an intuitive way, let $m_i$ and $r_i$ be the midpoint and
half-width of $I_i$. Write $\Delta_i=m_i+\delta_i$, with
$|\delta_i|\leq r_i$. For a smooth $F$, Taylor's theorem gives
\begin{equation}
 F(m_i+\delta_i)=F(m_i)+\delta_i F'(m_i)+R_i,\qquad
 |R_i|\leq\frac{r_i^2}{2}\max_{|\Delta-m_i|\leq r_i}|F''(\Delta)| .
 \label{eq:general}
\end{equation}
For each listed primary, the displacement $\delta_i$ is common to all
crossing equations. Each equation has its own remainder $R_i$.
Allowing these remainders to vary independently within their bounds
preserves every exact solution. We can then minimize and maximize
$\delta_i$ directly as a primal variable in a linear program.
When $c$ varies, we use the shifted dimensions $\Delta+(1-c)/12$ and
bound $c$ by refining the interval for the vacuum value $(1-c)/12$.
For clarity, we have simplified the description of the refinement step.
Appendix~\ref{app:algorithm} gives the full algorithm. We will release the
implementation in the \paperrepolink{project's GitHub repository}.

\Needspace{.75\textheight}
\section{Main result}
\label{sec:result}

We apply the iterative modular bootstrap to several candidate irrational
CFTs proposed in Ref.~\cite{Mazac:2026bbq}.
Table~\ref{tab:candidates} summarizes our bounds on the central charge
$c$ and the scalar gap $\Delta_{\mathrm{gap}}$.
The full set of spectral bounds we obtained for each theory will be
available in the \paperrepolink{project's GitHub repository}.

\begin{table}[H]
\centering
\small
\setlength{\tabcolsep}{4pt}
\begin{tabular*}{\linewidth}{@{\extracolsep{\fill}}lccc@{}}
\toprule
CFT & $c$ & Symmetry input & $\Delta_{\mathrm{gap}}$ \\
\midrule
\CandidateBoundsRows
\bottomrule
\end{tabular*}
\caption{Conditional bounds on $c$ and the lowest nonidentity scalar
dimension $\Delta_{\mathrm{gap}}$ for the candidates of
Ref.~\cite{Mazac:2026bbq}. Parentheses give the maximum deviation in
units of the last digit, rounded outward.
$^{\dagger}$\,For $\mathcal T_2$ the bootstrap leaves the input interval
for the lightest scalar unchanged.}
\label{tab:candidates}
\end{table}

We assume a compact unitary bosonic CFT with a unique vacuum,
$c_L=c_R=c$ and parity symmetry.
For $\mathcal T_1$, self-gauging means that gauging a nonanomalous
internal $\mathbb Z_2$ preserves the torus spectrum.

Table~\ref{tab:inputs} lists the initial range of $c$ and the assumptions
on symmetries and the scalar spectrum for each calculation.
For $\mathcal T_1$ and $\mathcal T_3$, we obtain the bounds without
specifying any individual dimension. For example, with the proposed
$\mathrm{SO}(3)_7$ lines and $1<c\leq 1.163$, allowing at most one
relevant singlet forces exactly one, at $\Delta\simeq 1.16562$.

\begin{table}[H]
\centering
\small
\setlength{\tabcolsep}{5pt}
\begin{tabularx}{\linewidth}{@{}llc>{\raggedright\arraybackslash}X@{}}
\toprule
CFT & Initial range of $c$ & Symmetry input & Scalar input \\
\midrule
\CandidateInputRows
\bottomrule
\end{tabularx}
\caption{Weakest assumptions found so far for Table~\ref{tab:candidates}.
Rows for a given theory are alternatives at fixed symmetry. We count
nonidentity local scalar Virasoro primaries with multiplicity. The fitted
and rounded lists are complete below the stated cutoff, with one scalar
per interval. $^{*}$\,For $1<c\leq 1.01$, the mixed four-point crossing
equation excludes the last eight cases.}
\label{tab:inputs}
\end{table}

The fitted intervals have radius $10^{-5}$ around the
\href{https://github.com/Canonical111/boundary/blob/6cc8ec72a4f6835dd7f71623983b9c11f4e42453/data/relevant_scalars.csv}{\textcolor{darkblue}{scalar dimensions}}
of Ref.~\cite{Mazac:2026bbq}. These fits used torus data.
We analyze the parent theory $\mathcal T_4$ and its $\mathbb Z_2$ gauging
$\widehat{\mathcal T}_4$ jointly, without assigning charges to the
input scalars. The first test uses three distinct intervals, one common
to both lists. The second uses the first three dimensions of each theory
rounded to four decimal places, with radius $10^{-4}$.

\begin{figure}[H]
\centering
\includegraphics[width=\linewidth]{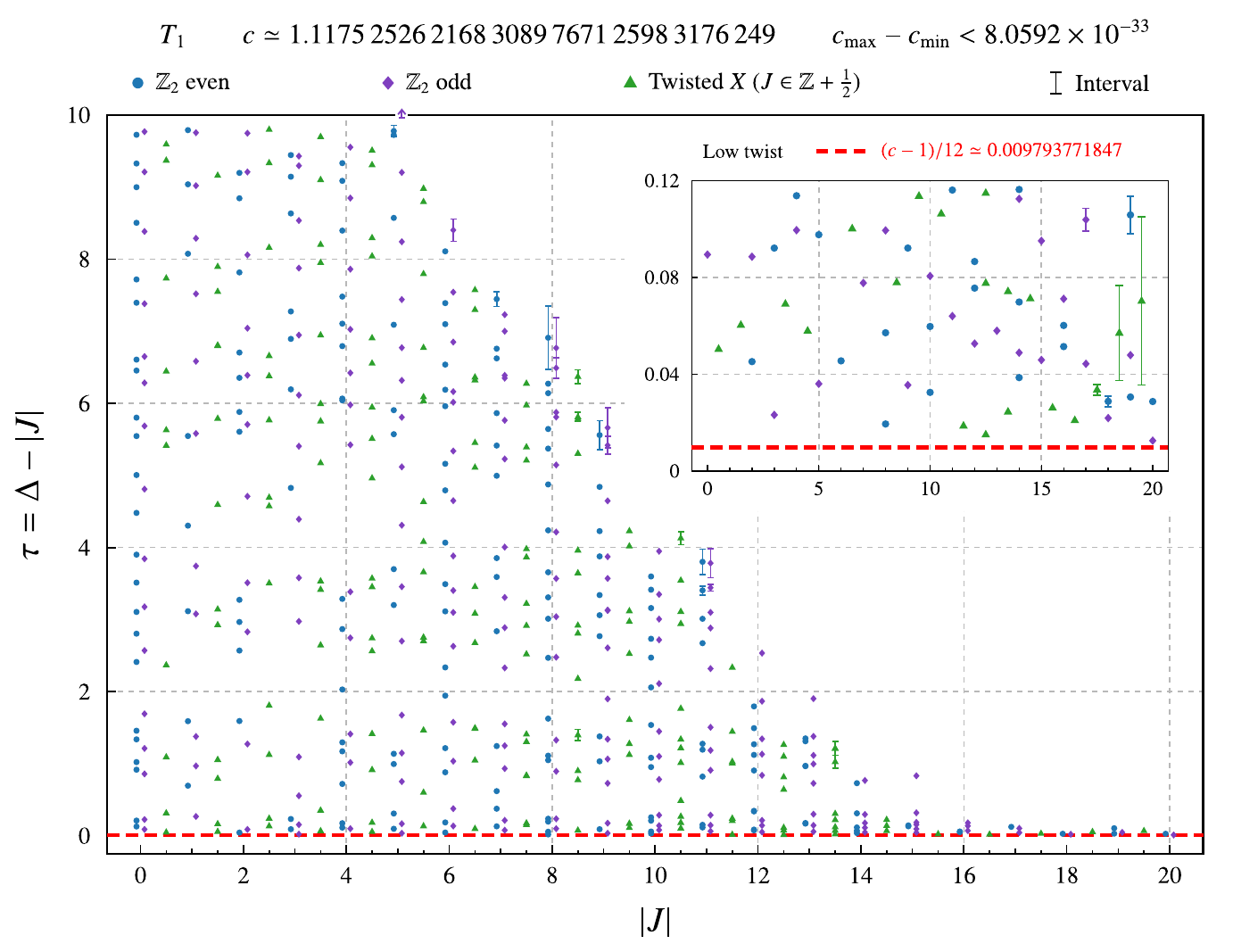}
\caption{Twist $\tau=\Delta-|J|$ versus absolute spin for nonvacuum
Virasoro primaries of $\mathcal T_1$. Circles and diamonds mark
$\mathbb Z_2$-even and odd local primaries, respectively, offset slightly
in the main panel. Triangles mark the twisted sector $X$. Markers show
interval midpoints, bars show the bounds, and the arrow indicates a
clipped interval. The red dashed line marks $(c-1)/12$. In the displayed
range we account for all local primaries with $\Delta<\TOneLocalCut$
and all primaries in $X$ with $\Delta<\TOneTwistedCut$.
Outside these ranges, blank regions may contain primaries that we
have yet to resolve.}
\label{fig:t1-spin-twist}
\end{figure}

Figure~\ref{fig:t1-spin-twist} shows our bounds on the
$\mathcal T_1$ spectrum~\cite{Mazac:2026bbq} from the coupled modular
equations~\eqref{eq:z2}.

We close this section with a few remarks.
\begin{enumerate}
 \item We chose the irrational candidates in Table~\ref{tab:candidates}
 for illustration. The method applies equally to rational CFTs, since
 Virasoro multiplicities are integers in both cases.

 \item Symmetry is crucial to our exclusions because the local spectrum
 must admit compatible defect sectors. Starting from $1.117\leq c\leq1.119$ and
 $\Delta_{\mathrm{gap}}\geq0.089$, 18 rounds without branching gave
 $\Delta_{\mathrm{gap}}\leq0.589$ with ordinary modular invariance and
 $\Delta_{\mathrm{gap}}\leq0.354$ with self-gauging. Neither run narrowed
 $c$. Our sharp bounds for $\mathcal T_1$ use both self-gauging and
 integer branching.

 \item Suppose the assumptions admit two theories with the same symmetry.
 If their primary counts differ below some threshold in one sector,
 branching on that count separates the theories. Refining each branch
 independently can then resolve both spectra and yield disjoint bounds
 on $c$. A single interval would conceal the gap between them.

 \item For $\mathcal T_2$ we imposed no internal symmetry. From round 22
 to round 62 of the direct iteration, the number of required primaries
 grew from 158 to 301, counting each pair of opposite spins once.
 The bounds on $c$ and the lightest scalar stayed fixed. One possible
 explanation for this plateau is that $\mathcal T_2$ has an unidentified
 symmetry that would supply additional modular equations.
 For $\mathcal T_1$, $\mathcal T_3$, $\mathcal T_4$ and
 $\widehat{\mathcal T}_4$, we see no comparable plateau. The precision
 continues to improve as we iterate and increase the derivative order.

 \item We solved millions of linear programs across our calculations.
 Individual solves are inexpensive, and searches for different
 functionals run in parallel. In a timing test for $\mathcal T_2$,
 six CPU cores took about 17 minutes to solve $56{,}277$ linear programs
 and check the resulting bounds over twelve rounds. We timed the
 subsequent verification at higher precision separately.

 \item Iteration can sharpen universal upper bounds on the scalar gap~\cite{Benjamin:2026qyi}. At fixed
 $c$, assume that no nonidentity scalar primary lies below a trial
 dimension $\Delta_{\mathrm{trial}}$. The first round may leave
 this possibility open. If later rounds exclude every branch, then
 $\Delta_{\mathrm{gap}}<\Delta_{\mathrm{trial}}$ for every CFT satisfying
 the remaining assumptions.

 \item Suppose the twists of nonidentity local Virasoro primaries are
 bounded away from zero. For $c>1$, modular invariance then forces
 these twists to accumulate at $(c-1)/12$~\cite{Pal:2022vqc}.
 At every sufficiently large integer spin $J$ there are primaries with
 $\tau=(c-1)/12+O(J^{-1/2}\log J)$~\cite{Pal:2023cgk}.
 The twist gap is therefore at most $(c-1)/12$, even if no primary
 attains this value. The lowest local twist in
 Figure~\ref{fig:t1-spin-twist} occurs at $|J|=20$ and lies in
 $\TOneSpinTwentyTwist$, above the red line at $\tau\simeq\TOneTwistThreshold$.
 For $|J|\leq\TOneTwistCutoff$, the minimum exceeds $\TOneLocalTwistFloor$
 and can occur only at $|J|=20$, $24$ or $26$. 
\end{enumerate}

\Needspace{7\baselineskip}
\section{Further results}
\label{sec:discussion}

\subsection{Higher-genus modular bootstrap, four-point crossing, and OPE}
\label{sec:genus-two}

We can constrain OPE coefficients by combining the torus bounds with
genus-two modular invariance and four-point crossing.

Sewing two three-holed spheres gives the genus-two partition function as
a sum over all ordered triples of Virasoro primaries, weighted by
$|C_{ijk}|^2$ in an orthonormal basis. On the three-sheeted cover with
cyclic twists at $0,1$ and inverse twists at $z,\infty$, exchanging
$0$ and $1$ gives~\cite[Eq.~(1.6)]{Cho:2017fzo}
\begin{equation}
 \sum_{i,j,k}|C_{ijk}|^2
 \bigl[\mathcal G_{ijk}(z)-\mathcal G_{ijk}(1-z)\bigr]=0,
 \qquad 0<z<1 .
 \label{eq:genus-two}
\end{equation}
Here $\mathcal G_{ijk}$ is the full genus-two block in the twist-field frame.
For $\mathcal T_1$~\cite{Mazac:2026bbq}, we label the Hermitian scalars
$\phi_i$ by increasing dimension, starting with the identity $\phi_0$.
The torus bounds imply that only the primary triples $(0,0,0)$, $(0,1,1)$,
$(0,2,2)$, $(1,1,2)$ and their permutations contribute negatively to the
elliptic expansion of the first derivative of \eqref{eq:genus-two} at $z=1/2$.
Normalization fixes the first three couplings, so an upper bound on
$|C_{112}|^2$ controls the entire positive sum.

We obtain this input from sphere crossing. For
$\langle\phi_i(0)\phi_i(z,\bar z)\phi_j(1)\phi_j(\infty)\rangle$ we have
\begin{equation}
 \sum_p C_{iip}\,\overline{C_{jjp}}\,\mathcal V^{(s)}_p(z,\bar z)
 =
 \sum_p |C_{ijp}|^2\,\mathcal V^{(t)}_p(1-z,1-\bar z) .
 \label{eq:mixed-sphere}
\end{equation}
The Virasoro blocks $\mathcal V_p^{(s,t)}$ for exchange of $p$ as
$z\to0,1$ include kinematic factors~\cite{Collier:2017shs}.
The products in \eqref{eq:mixed-sphere} fix the relative signs in
Table~\ref{tab:t-one-ope}. For $i=p=2$ and $j=3$, we find $C_{222}C_{233}<0$.

Sphere crossing with the four lightest nonidentity scalars gave upper
bounds on $|C_{ijk}|^2$ for \TOneSphereBounds{} of the \TOneAllowedTriples{}
unordered triples of relevant nonidentity scalars allowed by $\mathbb Z_2$.
Genus-two crossing supplied the remaining \TOneAdditionalBounds{} bounds,
including one on $|C_{666}|^2$ even though $\phi_6$ was absent from the
external fields. Applying these bounds to all \TOneRelevant{} scalars
on the sphere forced at least \TOneNonzeroTriples{} couplings to be
nonzero. With descendants through chiral level two (six for the vacuum),
we account for at least \TOneGenusShare{} of the positive sum in the
genus-two derivative.

\begin{table}[H]
\centering
\begin{tabular}{@{}lrrr@{}}
\toprule
OPE coefficient & Lower bound & Upper bound & Previous fit \\
\midrule
\TOneSignedOPERows
\bottomrule
\end{tabular}
\caption{Signed OPE bounds for $\mathcal T_1$ with $C_{112},C_{116}>0$.
The fits~\cite{Mazac:2026bbq} are shown only for comparison.}
\label{tab:t-one-ope}
\end{table}

\Needspace{15\baselineskip}
\section*{Acknowledgments}
\addcontentsline{toc}{section}{Acknowledgments}
\begingroup
\small
Z.Z.\ thanks Dalimil Maz\'a\v{c} for collaboration on a companion project
and Nathan Benjamin and Wei Li for helpful discussions.
Z.Z.\ is supported by Simons Foundation grant~\#994308 for the Simons
Collaboration on Confinement and QCD Strings.
Research at Perimeter Institute is supported in part by the Government of Canada
through Innovation, Science and Economic Development Canada and by the
Province of Ontario through the Ministry of Colleges, Universities,
Research Excellence and Security.

\textbf{Code and data availability.}
We will release the code, numerical data and records of the bootstrap
calculations at \paperrepolink{\mbox{\texttt{\paperrepo}}}.

\textbf{Use of artificial intelligence.}
The author used GPT-6.3~Astra and Claude Opus~5.6 to develop and test
the numerical methods, run calculations, analyze the results, and draft
and revise the manuscript.
The author takes responsibility for the content of this paper.\par
\endgroup

\Needspace{.6\textheight}
\appendix
\section{Details of the iterative modular bootstrap}
\label{app:algorithm}

\subsection{Crossing vectors}

We use the reduced partition function $\widehat Z=\sqrt y\,|\eta(\tau)|^2 Z$,
where $\tau=x+iy$ and $\eta$ is the Dedekind eta function. The prefactor
is modular invariant. With $q=e^{2\pi i\tau}$, the character for $c>1$ is
$\chi_h=q^{h-(c-1)/24}/\eta(\tau)$ for $h>0$. For $h=0$ we multiply
the same expression by $1-q$ to remove the level-one null state.
Thus a primary with $h,\bar h>0$ contributes
\begin{equation}
 \sqrt y\,e^{-2\pi y u+2\pi i xJ},\qquad
 v=\frac{1-c}{12},\qquad u=\Delta+v .
 \label{eq:shift}
\end{equation}
For any expression $K(u,J)$ derived from a long character, the vacuum
contributes
\begin{equation}
 K(v,0)-K(v+1,1)-K(v+1,-1)+K(v+2,0)
 \label{eq:vacuum}
\end{equation}
by the factor $(1-q)(1-\bar q)$. At $\Delta=|J|>0$ a chiral primary
contributes $K(u,J)-K(u+1,J-\operatorname{sgn}J)$. We apply these
subtractions before pairing opposite spins under parity. We count each
scalar copy and each nonzero-spin pair once, including both orientations
in the crossing vector of a pair.

\paragraph{Modular equations in symmetry sectors.}
For a vector $\mathbf Z$ of sector partition functions we impose
the modular transformation laws~\cite[Eq.~(4.2)]{Lin:2023uvm}
\begin{equation}
 \mathbf Z(-1/\tau)=\mathsf S\mathbf Z(\tau),\qquad
 \mathbf Z(\tau+1)=\mathsf T\mathbf Z(\tau).
 \label{eq:sector-modular}
\end{equation}
Each sector has nonnegative integer Virasoro multiplicities. The
diagonal entry of $\mathsf T$ fixes $e^{2\pi iJ}$ in that sector.
For $\mathcal T_2$ we use only the ordinary partition function, with
$\mathsf S=\mathsf T=1$.

\paragraph{Gauging and self-gauging.}
For a nonanomalous internal $\mathbb Z_2$, decompose the ordinary Hilbert
space into even and odd states with traces $E$ and $O$. Twisting the
spatial boundary condition by the generator gives a second Hilbert space
with even and odd traces $\widetilde E$ and $X$~\cite{Lin:2019kpn,Lin:2021udi}.
For $\mathcal T_4$ and its gauging $\widehat{\mathcal T}_4$ the local
partition functions are $E+O$ and $E+\widetilde E$, respectively.
They share $E$, while $O$ and $\widetilde E$ are independent unknowns.
In the order $(E,O,\widetilde E,X)$ we use~\cite[Eq.~(4.4)]{Lin:2023uvm}
\begin{equation}
 \mathsf S=\frac12\begin{pmatrix}
  1&1&1&1\\1&1&-1&-1\\1&-1&1&-1\\1&-1&-1&1
 \end{pmatrix},\qquad
 \mathsf T=\operatorname{diag}(1,1,1,-1).
 \label{eq:z2-pair}
\end{equation}
Parity pairs opposite spins within each trace.
For $\mathcal T_1$, self-gauging requires $E+O=E+\widetilde E$ at
every $\tau$. Setting $\widetilde E=O$ gives, in the order $(E,O,X)$,
\begin{equation}
 \mathsf S=\frac12\begin{pmatrix}1&2&1\\1&0&-1\\1&-2&1\end{pmatrix},
 \qquad \mathsf T=\operatorname{diag}(1,1,-1).
 \label{eq:z2}
\end{equation}
In particular $2O(-1/\tau)=E(\tau)-X(\tau)$. The half-integer spins in
$X$ therefore constrain the local spectrum, whose spins are integral.

\paragraph{The $\mathrm{SO}(3)_7$ lines of $\mathcal T_3$.}
We assume the topological lines proposed in Ref.~\cite{Mazac:2026bbq}
form the integer-spin subcategory of $\mathrm{SU}(2)_7$. The labels
$a,b=0,1,2,3$ refer to lines and are independent of the spacetime
spin $J$. The sixteen sector traces $Z_{ab}$ obey
\begin{align}
 Z_{ab}(-1/\tau)&=\sum_{r,s=0}^3 U_{ar}U_{bs}Z_{rs}(\tau),\qquad
 U_{ar}=\frac23\sin\!\left(\frac{\pi(2a+1)(2r+1)}{9}\right),\nonumber\\
 Z_{ab}(\tau+1)&=\exp\!\left[\frac{2\pi i}{9}
    \bigl(a(a+1)-b(b+1)\bigr)\right]Z_{ab}(\tau).
 \label{eq:so37}
\end{align}
Parity pairs $(a,b,J)$ with $(b,a,-J)$. Only the four diagonal
sectors contribute to the local partition function $\sum_{a=0}^3 Z_{aa}$.
The off-diagonal sectors describe defect states. A line $r$ encircling
a local primary in $Z_{aa}$ acts by $U_{ra}/U_{0a}$. Thus a singlet
in Table~\ref{tab:inputs} is a nonidentity scalar in $Z_{00}$, on which
every line acts as it does on the vacuum.

\paragraph{Equations at fixed points.}
Apply the reduction in \eqref{eq:shift} to every trace. Around
$p=i$ or $\rho=e^{2\pi i/3}$, put $z=(\tau-p)/(\tau-\bar p)$ and
$\beta_p=2\pi\operatorname{Im}p$.
After dividing out $\sqrt{(\operatorname{Im}p)(1-|z|^2)}$, a long
representation contributes to the coefficient of $z^n\bar z^m$ the factor
\begin{equation}
 e^{2\pi i J\operatorname{Re}p-\beta_p u}
 L_n^{(-1/2)}\!\left(\beta_p(u+J)\right)
 L_m^{(-1/2)}\!\left(\beta_p(u-J)\right),
 \label{eq:laguerre}
\end{equation}
where $L_n^{(-1/2)}$ is a generalized Laguerre polynomial.
The modular map fixing $p$ rotates $z$ by $\omega_p$, with
$(\omega_i,\mathsf M_i)=(-1,\mathsf S)$ and
$(\omega_\rho,\mathsf M_\rho)=(e^{-2\pi i/3},\mathsf S\mathsf T)$.
For a primary in trace $g$, multiply \eqref{eq:laguerre} by column $g$ of
$\omega_p^{n-m}\mathbf 1-\mathsf M_p$.
The sum over primaries with multiplicity vanishes. We use its real and
imaginary parts. For an invariant trace the nontrivial equations have
$n+m$ odd at $i$ and $n-m\not\equiv0\bmod 3$ at $\rho$.

\paragraph{Equations on the imaginary axis.}
For $0<\mu<2\pi$ the $S$ transformation at $\tau=i\mu/(2\pi)$ gives
a further equation. Projecting onto the trace containing the vacuum,
denoted by $0$, gives the term per long representation in trace $g$,
\begin{equation}
 \frac{\mathsf S_{0g}}{\mathsf S_{00}}e^{-\mu u}
 -\frac{2\pi}{\mu\mathsf S_{00}}\,\delta_{g0}\,e^{-4\pi^2 u/\mu}.
 \label{eq:thermal}
\end{equation}
We collect finitely many such equations and fixed point derivatives in
a real vector $\mathbf F_s(u)$. The channel $s$ specifies the trace,
spin and type of character. Each equation holds exactly.

\subsection{Linear functionals and integer counts}
\label{app:counts}

List each required copy with its own label $a$, starting with the vacuum
$a=0$. Each has an interval $B_a$ for $u_a$. The remaining copies $j$
range over allowed sets $D_s$ in each channel. Crossing becomes
\begin{equation}
 \sum_a \mathbf F_{s_a}(u_a)+\sum_j \mathbf F_{s_j}(u_j)=0,\qquad
 u_a\in B_a,\quad u_j\in D_{s_j}.
 \label{eq:split}
\end{equation}
We wish to bound a sum of functions $H_a$ on the listed copies and
$H_s^{\rm rem}$ on the rest. Minimize $\sum_a b_a$ over a real linear
functional $\alpha$ and real numbers $b_a$, subject to
\begin{align}
 \alpha\cdot\mathbf F_{s_a}(u)+b_a &\geq H_a(u)
       &&(u\in B_a),\nonumber\\
 \alpha\cdot\mathbf F_s(u)&\geq H_s^{\rm rem}(u)
       &&(u\in D_s).
 \label{eq:dual}
\end{align}
Summing these inequalities and using \eqref{eq:split} proves
\begin{equation}
 \sum_a H_a(u_a)+\sum_j H_{s_j}^{\rm rem}(u_j)\leq
 M,\qquad M=\sum_a b_a .
 \label{eq:objective}
\end{equation}
Any verified choice suffices. Optimality affects only the strength of
the bound.

\paragraph{Counting and ordering.}
At a threshold $u_*$ in shifted dimension, let $N_{<u_*}$ and
$N_{\leq u_*}$ count the remaining copies in one channel with $u<u_*$
and $u\leq u_*$, respectively.
Use $H_s^{\rm rem}=\mathds{1}_{u\leq u_*}$ in that channel for an upper
bound $M_+$, and $H_s^{\rm rem}=-\mathds{1}_{u<u_*}$ in a separate search
for $M_-$. Set all other targets to zero.
Integrality gives~\cite{Fitzpatrick:2023lvh,Benjamin:2026qyi}
\begin{equation}
 \lceil-M_-\rceil\leq N_{<u_*}\leq N_{\leq u_*}\leq\lfloor M_+\rfloor .
 \label{eq:count}
\end{equation}
If at most $k-1$ copies lie at or below one threshold and at least $k$
lie strictly below another, the $k$th copy lies strictly between the
two thresholds. We can move it to the first
sum in \eqref{eq:split}. If both rounded bounds equal $k$ at a single
cut, we list all $k$ copies and restrict the remainder to lie above it.
The annulus bootstrap also uses previously determined integer
multiplicities to constrain higher levels~\cite{Friedan:2013bha}.

\paragraph{Refining dimensions and the central charge.}
For a listed copy with $B_a=[m-r,m+r]$, $r>0$, choose
$H_a(u)=\pm(u-m)/r$ and zero elsewhere. The two upper bounds give
\begin{equation}
 B_a\ \longleftarrow\ B_a\cap[m-rM_-,\,m+rM_+].
 \label{eq:movement}
\end{equation}
In particular, $B_0=[v_-,v_+]$ implies $1-12v_+\leq c\leq1-12v_-$.
We recover $\Delta_a=u_a-v$. To retain an input constraint
$\Delta_a^-\leq\Delta_a\leq\Delta_a^+$, add $\gamma(u_a-v-\Delta_a)=0$
to the left side of \eqref{eq:objective}. For any real $\gamma$, this
amounts to adding $\gamma u$ to $H_a(u)$, subtracting $\gamma u$ from
$H_0(u)$, and adding $\max(-\gamma\Delta_a^-,-\gamma\Delta_a^+)$ to $M$.

\paragraph{Nearby primaries.}
For two ordered copies in $[m-r,m+r]$ put $x_i=(u_i-m)/r$, $i=1,2$.
Target $x_i/2$ on each copy to bound the mean $p=(x_1+x_2)/2$.
Target $x_i^2/2$ on each to bound $q_2=(x_1^2+x_2^2)/2$. Negate both
targets in each search for the lower bounds. Then
\begin{equation}
 x_{1,2}=p\mp\sqrt{q_2-p^2}.
 \label{eq:pair}
\end{equation}
Intersect the moment bounds with those implied by the individual
intervals. Intersect the range of $q_2-p^2$ with $[0,\infty)$ before
taking the square root. An empty intersection excludes the case.

\subsection{Integer branching}
\label{app:branches}

If \eqref{eq:count} allows several integers, we can refine the spectrum
separately for each possible count. For a positive integer $m$,
we split the possibilities into $N_{<u_*}\leq m-1$ and $N_{<u_*}\geq m$.
The two cases exhaust all integer counts. In the first case the $m$th
remaining copy, if present, must lie at or above $u_*$. In the second we
can list at least $m$ copies below $u_*$ with unit weight. We can also
split a set of already listed copies by how many lie below a cut.

For a trial scaling dimension $\Delta_{\mathrm{trial}}$, we account
for the uncertainty in $v$ using
\[
 u<\Delta_{\mathrm{trial}}+v_-\quad\Longrightarrow\quad
 \Delta<\Delta_{\mathrm{trial}}\quad\Longrightarrow\quad
 u<\Delta_{\mathrm{trial}}+v_+ .
\]
Thus we use the left cut for a lower count bound and the right cut for
an upper bound. A primary exactly at a cut belongs to the upper bin.
When checking continuous inequalities we include the cut in both bins,
which can only weaken a bound.

We also branch over symmetry assignments. For example, suppose a
dimension interval contains one scalar in $\mathcal T_4$ and one in
$\widehat{\mathcal T}_4$. Since their spectra are $E+O$ and
$E+\widetilde E$, there are two possibilities. A single scalar in $E$
accounts for both counts, or there is one scalar in each of $O$ and
$\widetilde E$. Only the first assignment forces the two dimensions to
coincide.

\paragraph{Example from $\mathcal T_1$.}
In the calculation with $1.117\leq c\leq1.119$ and
$\Delta_{\mathrm{gap}}\geq0.05$, one branch required exactly two
$|J|=3/2$ pairs in $X$ below $\Delta=2.10$. Their ordered dimensions
$\Delta_1,\Delta_2$ both lay in $[1.560349,1.666386]$.
We split according to whether zero, one or two pairs lay below $1.59$.
In the zero and two cases, separate functionals gave negative upper
bounds on a count of unlisted even scalars. This contradicts
nonnegativity. The surviving case therefore satisfies
\[
 1.560349\leq\Delta_1<1.59\leq\Delta_2\leq1.666386 .
\]
Each branch retains its own counts, sector assignments and bounds on
$c$ and the ordered dimensions. We discard a branch only after proving
a contradiction. A failed search leaves its previous bounds in force.
We take the union over all surviving branches, keeping disjoint
intervals separate.

\subsection{Controlling the error on continuous intervals}
\label{app:verification}

We use HiGHS~\cite{Huangfu:2018} to search for $\alpha$ on a finite
grid. A grid can miss a narrow violation of \eqref{eq:dual}.
We therefore fix the proposed coefficients, treat their stored values
as exact rational numbers, and check the inequalities with outward
rounding using Arb~\cite{Johansson:2017}. We recompute the $b_a$ from
bounds over the full intervals before rounding any count.

\paragraph{A polynomial lower bound.}
At fixed spin the contraction $f_s(u)=\alpha\cdot\mathbf F_s(u)$ is a
finite sum of polynomials times exponentials by
\eqref{eq:laguerre} and \eqref{eq:thermal}. We combine terms with the
same rate before estimating errors.
Split at every discontinuity of the target $H$. On each remaining
interval write $u=a+wt$ with $0\leq t\leq1$. We can then write
\begin{equation}
 G(t)=e^{\lambda u}\big[f_s(u)-H(u)\big]
     =\sum_\nu A_\nu(t)e^{s_\nu t},\qquad
 A_\nu(t)=\sum_l a_{\nu l}t^l .
 \label{eq:cell}
\end{equation}
For a listed copy take $\lambda=0$, so a lower bound on $G$ gives an
upper bound on $H-f_s$. When only the sign matters, multiplication by
a positive exponential is harmless. For example, a term
$P(u)e^{-\beta u}$ gives $A(t)=e^{(\lambda-\beta)a}P(a+wt)$ and
$s_\nu=(\lambda-\beta)w$. Include $-H$ in the same expansion.

Taylor's theorem bounds the error uniformly on the interval,
\begin{equation}
 T_K(s,t)=\sum_{k=0}^K\frac{(st)^k}{k!},\qquad
 |e^{st}-T_K(s,t)|\leq
 E_K(s)=\frac{|s|^{K+1}}{(K+1)!}\max(1,e^s).
 \label{eq:taylor}
\end{equation}
Since $|A_\nu(t)|\leq\sum_l|a_{\nu l}|$, a polynomial lower bound is
\begin{equation}
 G(t)\ \geq\ Q(t)=
 \sum_\nu A_\nu(t)T_K(s_\nu,t)
 -\sum_\nu E_K(s_\nu)\sum_l|a_{\nu l}|.
 \label{eq:remainder}
\end{equation}
The last term accounts for the Taylor remainder, as in \eqref{eq:general}.
Expanding the contracted functional lets us use higher orders without
introducing a variable for every power of the dimension.

Write $Q(t)=\sum_{k=0}^D q_k\binom Dk t^k(1-t)^{D-k}$ in the Bernstein
basis~\cite{Reehorst:2026vqe}. The basis functions are nonnegative
and sum to one, hence $G(t)\geq\min_k q_k$. We subdivide the interval
if the bound is too weak. For a listed copy we take $b_a$ at least as
large as the negative of the lowest bound over $B_a$. For the remaining
spectrum we must prove $G\geq0$ on every allowed interval.

\subsection{Arbitrarily large dimensions and spins}
\label{app:tail}

Take $U>0$ above all counting thresholds. The target on the remaining
spectrum vanishes for $u\geq U$. Let $v_-$ be the lower endpoint for
$v$. Unitarity gives $u\geq |J|+v_-$, so only finitely many spins
require interval checks below $U$. Above $U$ we use one estimate
uniform in spin.

For $\xi=\beta_p(u\pm J)$ the generating function for a chiral factor in
\eqref{eq:laguerre} is
\begin{equation}
 \sum_{n\geq0}e^{-\xi/2}L_n^{(-1/2)}(\xi)z^n
 =\frac{1}{\sqrt{1-z}}\exp\!\left[-\frac{\xi}{2}\,\frac{1+z}{1-z}\right].
 \label{eq:gen}
\end{equation}
On $|z|=r<1$ the real part of $(1+z)/(1-z)$ lies between
$h_r=(1-r)/(1+r)$ and $1/h_r$. The two arguments $\xi$ sum to
$2\beta_p u$ and each is at least $\beta_p v_-$. At most one is negative.
Applying Cauchy's coefficient estimate to both factors bounds the
derivative contribution per orientation by
\begin{equation}
 |f_{\rm der}(u)|\leq D_r e^{-\kappa_r u},\qquad
 D_r=\frac{W r^{-\Lambda}}{1-r}
       \exp\!\left(\frac{-4\pi v_-r}{1-r^2}\right),\qquad
 \kappa_r=\pi\sqrt3\,h_r .
 \label{eq:cauchy}
\end{equation}
Here $\Lambda$ is the maximum $n+m$ and $W$ bounds the sum of absolute
derivative coefficients including the sector factors.

In each sector write the contribution from \eqref{eq:thermal} as
$\sum_b w_b e^{-bu}$, combining equal rates. We include a thermal
equation with $\mu<\pi\sqrt3$ and require the slowest term to have
rate $b_*<\pi\sqrt3$ and positive coefficient $w_*$ in every sector.
We can then choose $0<r<1$ with $\kappa_r>b_*$. A sufficient test is
\begin{equation}
 2D_r e^{-(\kappa_r-b_*)U}
 +\sum_{b>b_*,\,w_b<0}|w_b|e^{-(b-b_*)U}
 <w_*(1-e^{-b_*}).
 \label{eq:tail}
\end{equation}
Indeed, divide by $e^{-b_*u}$ and discard positive terms at faster
rates. Subtracting a chiral null state at $u+1$ can at most double the
derivative bound and leaves a fraction $1-e^{-b_*}$ of the leading
thermal term. The left side decreases as $U$ increases, so this check
covers the infinite tail. No upper cutoff on the spectrum is imposed.

\clearpage
\phantomsection
\addcontentsline{toc}{section}{References}
\begingroup
\raggedright
\setlength{\bibsep}{3pt plus 1pt minus 1pt}
\bibliographystyle{JHEP}
\bibliography{refs}
\endgroup

\end{document}